\PassOptionsToPackage{main=english}{babel}
\documentclass[twocolumn]{jetpl}
\inputencoding{utf8}
\usepackage[T1]{fontenc}
\usepackage{lmodern}
\usepackage{bm}
\usepackage{url}
\usepackage{balance}
\makeatletter
\bbl@cite@choice
\makeatother

\begin{document}
\lat
\selectlanguage{english}
\title{Nonequilibrium enhancement of electron cooling in NIS tunnel junctions}
\rtitle{Nonequilibrium enhancement of electron cooling}
\author{E. S. Amirov, V. D. Pashkovskaia, and A. S. Vasenko}
\rauthor{E. S. Amirov, V. D. Pashkovskaia, and A. S. Vasenko}
\address{HSE University, 101000 Moscow, Russia}
\abstract{We study electron cooling in diffusive normal metal--insulator--superconductor tunnel junctions with a nonequilibrium superconducting lead. Within the relaxation-time approximation, the cooling power can exceed that of a junction with an equilibrium superconducting electrode if charge imbalance relaxes much more slowly than the energy mode. The mechanism is the suppression of the electric current $I$ by persistent charge imbalance, which reduces the electrical power $IV$, while fast energy relaxation largely preserves the energy current into the superconductor. The enhancement also persists at weaker injection. The results describe qualitative trends within the model rather than quantitative predictions for a specific material. We discuss the physical origin and experimental feasibility of the required relaxation hierarchy.}
\maketitle
\thispagestyle{plain}
\raggedbottom
\setlength{\textfloatsep}{9pt plus 2pt minus 2pt}
\setlength{\dbltextfloatsep}{9pt plus 2pt minus 2pt}
\setlength{\dblfloatsep}{7pt plus 2pt minus 2pt}

\section{Introduction}
Electronic refrigeration in superconducting hybrid structures provides a way of cooling the electron subsystem without cooling the entire solid. In a normal metal--insulator--superconductor (NIS) junction, the gap $\Delta$ in the superconducting density of states acts as an energy filter: an appropriate dc bias preferentially extracts energetic electrons from the normal electrode \cite{Giazotto2006,Virtanen2007,Muhonen2012,Courtois2014,PekolaKarimi2021,Majidi2024,Lemziakov2024}. In this sense, the device realizes an electronic refrigeration mechanism analogous to the Peltier effect in semiconductor systems \cite{Seeger2004}. In a conventional NIS junction, the cooling power (the heat current leaving the normal electrode) reaches its maximum at a bias slightly below the gap, $eV\lesssim\Delta$. As the bias is increased beyond the gap voltage, the electric current $I$ and the associated Joule power $IV$ rise rapidly, eventually turning cooling into heating. Following the single-junction experiment of Nahum et al. \cite{Nahum1994}, a symmetric double-junction (SINIS) refrigerator demonstrated cooling from 300 to approximately 100~mK \cite{Leivo1996}. Further optimization of large-area junctions with efficient quasiparticle evacuation enabled cooling from 150 to 30~mK \cite{Nguyen2014}. Applications to cryogenic detectors have motivated extensive efforts to optimize such devices \cite{Clark2005,ONeil2012}. In particular, a cold-electron bolometer incorporating a hybrid Al/Fe absorber, improved quasiparticle evacuation and normal metal traps achieved an electron temperature of 65~mK at a phonon temperature of 300~mK \cite{Gordeeva2020}.

Two aspects of the transport problem are especially important. First, Cooper pair transfer via Andreev reflection \cite{Andreev1964} produces a subgap current $I_A$. Coherent diffusion in the electrodes can considerably increase the probability of two-electron tunneling \cite{HN1993,HN1994}. Andreev reflection carries no energy current relative to the condensate chemical potential. Its contribution to the cooling power is the Andreev Joule heating term $-I_A V$. This heat is deposited in the normal metal and dominates over single-particle cooling at sufficiently low temperatures. The resulting low-temperature limitation has been studied theoretically \cite{Bardas1995,Vetal2010} and experimentally \cite{Rajauria2008,Rajauria2009b}. Magnetic control of the Andreev channel offers one route to improving refrigeration, for instance by using a ferromagnetic spin valve or a spin-filter barrier \cite{Ozaeta2012cool,Kawabata2013}. The effect of spin splitting is not universally beneficial: a weak exchange or Zeeman field can instead increase the Andreev current in certain bias ranges \cite{Ozaeta2012and}.

Second, the accumulation of injected quasiparticles on the superconducting side of the tunnel barrier can seriously limit cooling. These excitations can tunnel back into the normal metal or generate phonons that return heat to the normal electrode \cite{Rajauria2009,VH2009}. Normal metal traps facilitate the removal of excess quasiparticles \cite{Pekola2000,GV2012,Nguyen2013,Courtois2016}, and active evacuation can be achieved in cascade refrigerators \cite{Nguyen2016}. The spatial profile of the superconducting gap, modified by the inverse proximity effect or a magnetic field, can also govern where quasiparticles accumulate, as demonstrated in hybrid single-electron devices \cite{Nakamura2017}. More generally, nonequilibrium and relaxation can substantially modify transport in diffusive superconducting tunnel structures \cite{Bezuglyi2017}. A microscopic description of such processes can be formulated in terms of the kinetic equations of nonequilibrium superconductivity \cite{LO1986}.

It is important to distinguish energy disequilibrium from charge imbalance, rather than to characterize the entire injected quasiparticle population by an elevated temperature. These two modes can relax over quite different distances, as shown by spatially resolved experiments and discussed in Refs.~\cite{Arutyunov2011,Arutyunov2018}. Our previous work \cite{VH2009} treated both modes in a diffusive superconducting lead and showed that nonequilibrium suppressed cooling in the regimes studied. At a fixed energy relaxation length, however, slower charge imbalance relaxation partially restored the cooling power. This raises the question of whether a further decrease in the charge imbalance relaxation rate can make the cooling power exceed that of the corresponding junction with an equilibrium superconducting electrode.

In this work we address this question using the kinetic solution of Ref.~\cite{VH2009}. We show that persistent charge imbalance can suppress the electric current and thus the Joule-heating term $IV$ more strongly than the energy current is suppressed by nonequilibrium. Within the relaxation-time approximation, this mechanism allows the cooling power to exceed its equilibrium value when energy relaxation is sufficiently fast. We illustrate this regime numerically and discuss the physical origin and experimental feasibility of the required relaxation hierarchy. We restrict our analysis to quasiparticle transport at intermediate temperatures and in the tunneling limit, where Andreev heating is less important than in the very low temperature regime.

\section{Model and transport equations}
\begin{figure}[!htbp]
 \centering
 \includegraphics[width=\linewidth]{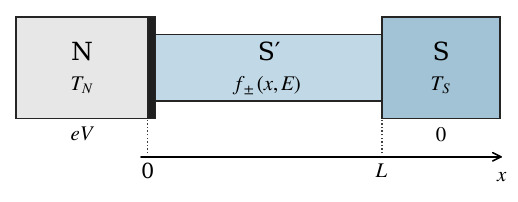}
 \caption{Fig.~\thefigure. Schematic of the voltage-biased NIS$'$S junction. The thin black region marks the insulator (I). The nonequilibrium diffusive superconducting lead S$'$ extends from $x=0$ to $x=L$ and is attached to an equilibrium superconducting reservoir S. The chemical potential of S is the reference.}
 \label{fig:geometry}
\end{figure}

We consider a voltage-biased $\mathrm{NIS'S}$ structure in the diffusive limit (Fig.~\ref{fig:geometry}), as in Ref.~\cite{VH2009}. The normal metal reservoir N is connected through a tunnel barrier I of normal-state resistance $R$ to a superconducting wire S$'$ of length $L$. At $x=L$ the wire is connected to an equilibrium superconducting reservoir S of the same material. The S$'$S interface is perfectly transparent. The bias $V$ is taken to drop across I, with the chemical potentials of N and S equal to $eV$ and zero, respectively ($e>0$ is the elementary charge). The reservoir temperatures are $T_N$ and $T_S$, and $T_c$ is the superconducting critical temperature. The coordinate $x$ is measured from the barrier along S$\prime$, and the energy $E$ relative to the condensate chemical potential. We assume a spatially uniform BCS gap $\Delta$, $\ell\ll\xi_0=\sqrt{D/(2\Delta)}\ll L$ (where $\ell$ is the elastic mean free path), and $\hbar=k_B=1$, where $D$ is the diffusion coefficient. At the tunnel interface we employ the Kupriyanov--Lukichev boundary conditions \cite{KL1988}. The diffusive barrier transparency $W=\xi_0/(2g_NR)\ll1$ is defined in terms of the normal-state conductance parameter $g_N$ of S$'$ (a segment of length $x$ has resistance $x/g_N$) \cite{Bezuglyi2005,Bezuglyi2006}. We neglect proximity corrections to the spectrum and retain the above-gap single-particle contributions only. In particular, the Andreev current and its associated heating are not included \cite{VH2009,Vetal2010}.

\begin{figure*}[!t]
 \centering
 \begin{minipage}{0.47\textwidth}\centering
 \includegraphics[width=\linewidth]{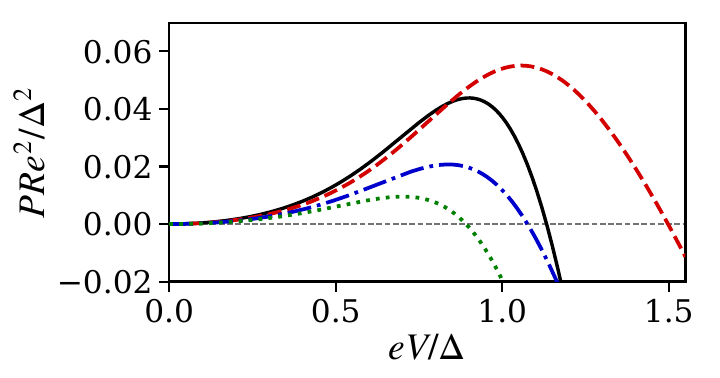}\\[-1mm](a)\end{minipage}\hfill
 \begin{minipage}{0.47\textwidth}\centering
 \includegraphics[width=\linewidth]{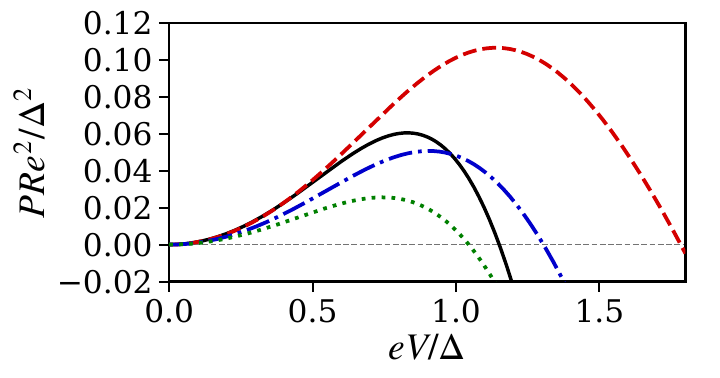}\\[-1mm](b)\end{minipage}
 \caption{Fig.~\thefigure. Cooling power as a function of bias at (a) $T_N=T_S=0.3T_c$ and (b) $T_N=T_S=0.5T_c$. In both panels $W=0.01$, $L=50\xi_0$, and $l_-=200\xi_0$. Solid black: equilibrium NIS junction. Dashed red, dash-dotted blue and dotted green: $l_+/\xi_0=5$, 10 and 15, respectively.}
 \label{fig:report}
\end{figure*}

The kinetic equations and their solution were obtained in Ref.~\cite{VH2009}. The distribution functions $f_+(x,E)$ and $f_-(x,E)$ in S$'$ describe the energy mode (symmetric in the electron and hole branches) and the charge imbalance mode (antisymmetric in the branches), respectively. Their phenomenological relaxation lengths are $l_\pm=\sqrt{D\tau_\pm}$, where $\tau_+$ and $\tau_-$ are the energy and charge imbalance relaxation times, treated as independent parameters.

We focus on $T_N=T_S=T$ and take $V\geq0$ without loss of generality. For $E>\Delta$, the distribution functions in the voltage-biased normal metal reservoir are given by
\begin{align}
 f_{-N}(E)&=n_F(E-eV)-n_F(E+eV),\notag\\
 f_{+N}(E)&=1-n_F(E-eV)-n_F(E+eV).
 \label{eq:fh}
\end{align}
Here $n_F(E)=[1+\exp(E/T)]^{-1}$ is the Fermi distribution function, and $N(E)=\theta(|E|-\Delta)|E|/\sqrt{E^2-\Delta^2}$ is the superconducting density of states normalized to its normal-state value, with $\theta$ the Heaviside step function. At the transparent interface $x=L$, the distribution functions attain the equilibrium values of S: $f_+(L,E)=f_{\rm eq}$ and $f_-(L,E)=0$, where $f_{\rm eq}=1-2n_F(E)=\tanh(E/2T)$. For convenience, we denote $F(E,V)=f_{-N}(E)$ and $H(E,V)=f_{\rm eq}-f_{+N}(E)$.

It is useful to express the interface solution of the kinetic problem in terms of dimensionless weights $B_\pm(E)$ describing the amount of nonequilibrium retained at the barrier:
\begin{align}
 B_\pm&=\frac{a_\pm}{1+a_\pm},\notag\\
 a_+&=\alpha_+\sqrt{N}\,\tanh(\beta_+\sqrt{N}),\notag\\
 a_-&=\frac{\alpha_-}{\sqrt{N}}\tanh\!\left(\frac{\beta_-}{\sqrt{N}}\right),\label{eq:weights}\\
 \alpha_\pm&=2Wl_\pm/\xi_0,\qquad \beta_\pm=L/l_\pm.\notag
\end{align}
In Eq.~\eqref{eq:weights} and below, $N=N(E)$, $F=F(E,V)$, and $H=H(E,V)$. Here $\alpha_\pm=(l_\pm/g_N)/R$ are resistance ratios and $\beta_\pm$ are length ratios. At the barrier, the distribution functions on the superconducting side are $f_-(0,E)=B_-F$ and $f_+(0,E)=f_{\rm eq}-B_+H$. The weights are between zero and one; larger $l_\pm$ lead to a larger corresponding weight. The electric current $I$ and the energy current $J_E$ into the superconductor are given by \cite{VH2009}:
\begin{align}
 I&=\frac{1}{eR}\int_\Delta^\infty\!dE\,NF(1-B_-),\label{eq:i}\\
 J_E&=\frac{1}{e^2R}\int_\Delta^\infty\!dE\,ENH(1-B_+).\label{eq:j}
\end{align}
The heat extracted per unit time from N is
\begin{equation}
 P=J_E-IV.\label{eq:p}
\end{equation}
Positive $P$ corresponds to cooling of the normal metal. The energy current is measured relative to the condensate chemical potential; subtracting $IV$ converts it into heat current out of N. Setting $B_+=B_-=0$ in Eqs.~\eqref{eq:i}--\eqref{eq:p} recovers the standard NIS result \cite{Leivo1996} for an equilibrium superconducting electrode. We denote the corresponding electric current, energy current and cooling power by $I_0(V)$, $J_{E0}(V)$ and $P_0(V)$, respectively, at the same bias and temperature.

\section{Cooling power}
In addition to the suppression of cooling reported in Ref.~\cite{VH2009}, the relaxation-time model yields a regime in which the maximum cooling power exceeds the equilibrium NIS value: charge imbalance persists over a long distance while energy relaxation is relatively fast.

In Fig.~\ref{fig:report} we vary $l_+$ at fixed $W=0.01$, $L=50\xi_0$ and $l_-=200\xi_0$. For $l_+=5\xi_0$, the formal maxima of the nonequilibrium cooling power exceed their equilibrium counterparts by about 26\% at $T=0.3T_c$ and 76\% at $T=0.5T_c$. Increasing $l_+$ to $10\xi_0$ and $15\xi_0$ reduces the cooling power.

\begin{figure*}[!t]
 \centering
 \begin{minipage}{0.47\textwidth}\centering
 \includegraphics[width=\linewidth]{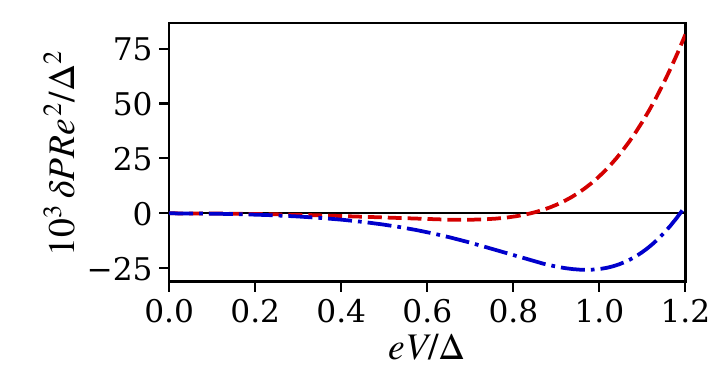}\\[-1mm](a)\end{minipage}\hfill
 \begin{minipage}{0.47\textwidth}\centering
 \includegraphics[width=\linewidth]{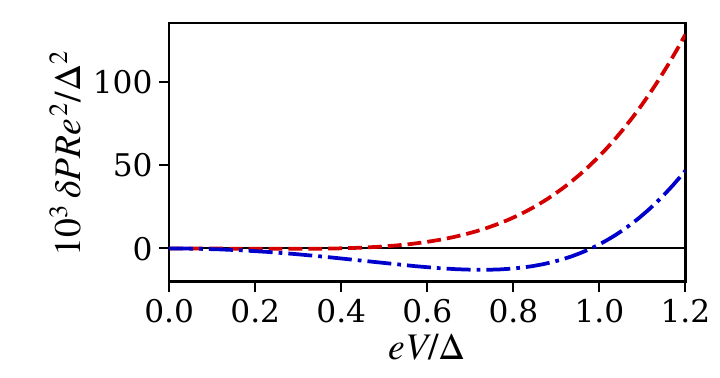}\\[-1mm](b)\end{minipage}
 \caption{Fig.~\thefigure. Difference $\delta P=P-P_0$ between the nonequilibrium and equilibrium cooling powers at the same bias, calculated from the same transport equations as Fig.~\ref{fig:report} at (a) $T=0.3T_c$ and (b) $T=0.5T_c$. Dashed red and dash-dotted blue: $l_+/\xi_0=5$ and 10, respectively. All other parameters are the same as in Fig.~\ref{fig:report}. The solid black line denotes $\delta P=0$.}
 \label{fig:delta}
\end{figure*}

To highlight the crossover between suppression and enhancement at a fixed bias, Fig.~\ref{fig:delta} shows the difference $\delta P(V)=P(V)-P_0(V)$ for $l_+/\xi_0=5$ and 10. For $l_+=5\xi_0$, the crossover occurs at $eV/\Delta\simeq0.84$ at $T=0.3T_c$ and at $eV/\Delta\simeq0.39$ at $T=0.5T_c$. Thus the voltage interval with enhanced cooling extends to lower biases at the higher temperature. For $l_+=10\xi_0$, the correction changes sign at higher biases ($eV/\Delta\simeq1.19$ and 0.98 at $T=0.3T_c$ and $0.5T_c$, respectively). A positive correction at higher biases does not necessarily imply positive cooling power, since $P_0$ can itself be negative.

\begin{figure*}[!t]
 \centering
 \begin{minipage}{0.47\textwidth}\centering
 \includegraphics[width=\linewidth]{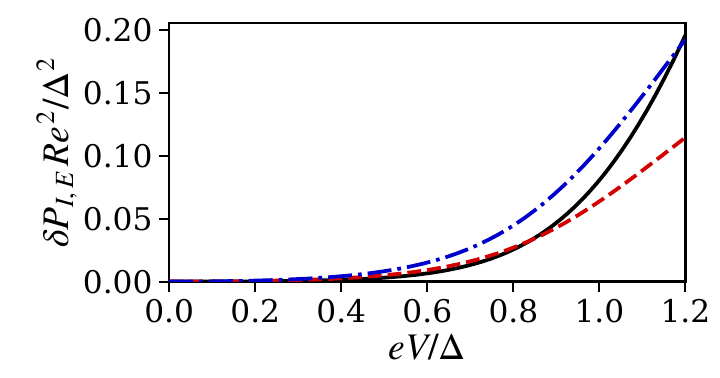}\\[-1mm](a)\end{minipage}\hfill
 \begin{minipage}{0.47\textwidth}\centering
 \includegraphics[width=\linewidth]{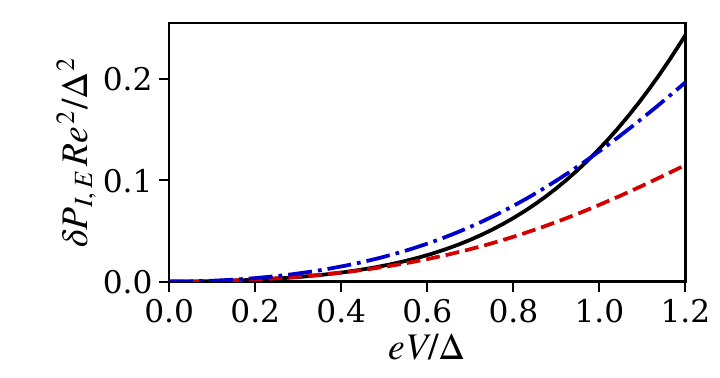}\\[-1mm](b)\end{minipage}
 \caption{Fig.~\thefigure. The two competing contributions in Eq.~\eqref{eq:deltaP} at (a) $T=0.3T_c$ and (b) $T=0.5T_c$, with the parameters of Fig.~\ref{fig:report}. Solid black: reduction of electrical power $\delta P_I$; dashed red and dash-dotted blue: loss of energy current $\delta P_E$ for $l_+/\xi_0=5$ and 10, respectively. Their differences give the curves in Fig.~\ref{fig:delta}.}
 \label{fig:balance}
\end{figure*}

The physical mechanism of the cooling power enhancement is evident from Eq.~\eqref{eq:p}. Increasing the charge imbalance relaxation length $l_-$ suppresses the electric current $I$ [Eq.~\eqref{eq:i}] and thus reduces the magnitude of the negative contribution $-IV$ to the cooling power. At the same time, sufficiently fast energy relaxation keeps the energy current $J_E$ [Eq.~\eqref{eq:j}] close to its equilibrium value. From Eq.~\eqref{eq:p}, the change in cooling power relative to equilibrium is
\begin{equation}
 \begin{aligned}
 \delta P&=\delta P_I-\delta P_E\\
 &=V(I_0-I)-(J_{E0}-J_E).
 \end{aligned}
 \label{eq:deltaP}
\end{equation}
Here $\delta P_I=V(I_0-I)$ describes the gain due to the suppression of the electric current, whereas $\delta P_E=J_{E0}-J_E$ accounts for the loss due to the reduction of the energy current. Figure~\ref{fig:balance} illustrates the competition between these two contributions. When the former exceeds the latter, the nonequilibrium cooling power exceeds its equilibrium value. The reduction of electrical power is independent of $l_+$, whereas the loss of energy current increases with $l_+$. The intersections of these curves determine the crossover biases in Fig.~\ref{fig:delta}.

\begin{figure*}[!t]
 \centering
 \begin{minipage}{0.47\textwidth}\centering
 \includegraphics[width=\linewidth]{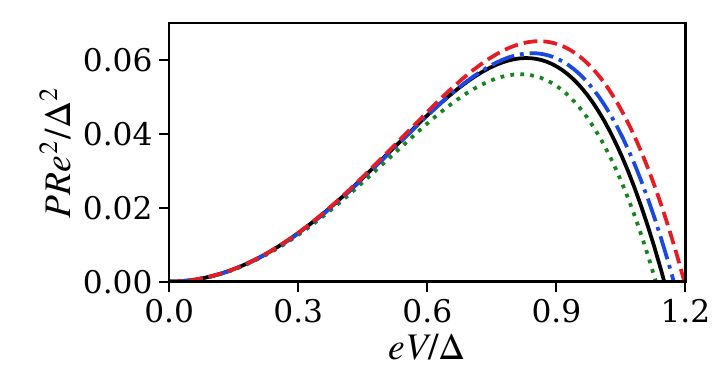}\\[-1mm](a)\end{minipage}\hfill
 \begin{minipage}{0.47\textwidth}\centering
 \includegraphics[width=\linewidth]{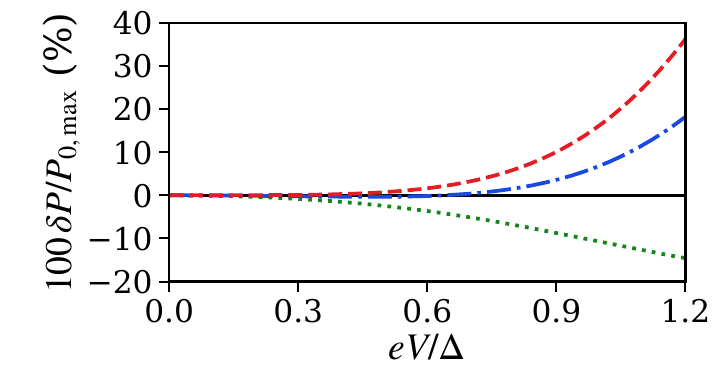}\\[-1mm](b)\end{minipage}
 \caption{Fig.~\thefigure. (a) Cooling power and (b) the nonequilibrium correction $\delta P=P-P_0$ in percent of the maximum equilibrium cooling power $P_{0,\mathrm{max}}=\max_V P_0(V)$, at $T=0.5T_c$, $W=10^{-3}$, $L=50\xi_0$ and $l_+=5\xi_0$. Dotted green, dash-dotted blue and dashed red: $l_-/\xi_0=5$, 30 and 200, respectively. Solid black: equilibrium cooling power in (a) and $\delta P=0$ in (b).}
 \label{fig:weak}
\end{figure*}

To examine the robustness of the predicted enhancement of the cooling power, we also consider weaker quasiparticle injection, for which deviations from equilibrium are smaller. In Fig.~\ref{fig:weak}, we keep $L=50\xi_0$ and $l_+=5\xi_0$ and vary $l_-$ at a lower transparency $W=10^{-3}$. Figure~\ref{fig:weak}(a) shows the cooling power, and Fig.~\ref{fig:weak}(b) shows its deviation from equilibrium. At $T=0.5T_c$, equal relaxation lengths ($l_-=l_+=5\xi_0$) lead to a reduction of the maximum cooling power by about 7.3\%, in agreement with the trend reported in Ref.~\cite{VH2009}. Increasing $l_-$ to $30\xi_0$ and $200\xi_0$ leads instead to an enhancement of the maximum cooling power by 2.2 and 7.5\%, respectively, compared with the equilibrium maximum. All these maxima occur at subgap biases. Thus the enhancement persists at lower barrier transparency.

\section{Discussion and conclusions}
An important question is whether the relaxation hierarchy required for the enhancement can be realized experimentally. The weak-injection calculations at $T=0.5T_c$ exhibit enhancement even for $l_-/l_+=6$, although this still corresponds to a substantial separation of relaxation times. For illustration, taking $\xi_0=100$~nm in a diffusive Al lead, the parameters $l_-=200\xi_0$ and $l_+=5\xi_0$ correspond to 20 and 0.5~$\mu$m, respectively. These lengths are illustrative model parameters, not measured relaxation lengths at these temperatures. Spatially resolved measurements on mesoscopic Al at ultralow temperatures, however, yielded the opposite hierarchy: the charge-imbalance relaxation length was 3--7~$\mu$m, whereas the energy relaxation length was 20--60~$\mu$m \cite{Arutyunov2011,Arutyunov2018}.

The situation is different close to the superconducting transition. According to the microscopic theory of Schmid and Sch\"on \cite{Schmid1975}, for electron--phonon relaxation near $T_c$,
\begin{equation}
 \tau_-=\frac{4T_c}{\pi\Delta(T)}\tau_+,\qquad
 \frac{l_-}{l_+}=\sqrt{\frac{4T_c}{\pi\Delta(T)}}.
 \label{eq:schmid}
\end{equation}
Since $\Delta(T)\propto(1-T/T_c)^{1/2}$ near $T_c$ \cite{Tinkham1996}, the length ratio $l_-/l_+$ increases as $(1-T/T_c)^{-1/4}$ \cite{Artemenko1979}. Long charge-imbalance lengths near the transition were also probed in experiments on Ta--Cu--Ta structures \cite{Ryazanov1981}.

The physical origin of this separation of time scales is that energy relaxation does not necessarily remove charge imbalance. Relaxation of the latter involves transfer of quasiparticle charge to the condensate, through branch mixing and pair processes \cite{Artemenko1979,Pethick1979}. These processes are most effective within an energy interval of order $\Delta$ above the gap, where quasiparticles are appreciably mixed electron--hole states. Near $T_c$, the thermal energy range is much wider than this interval. Quasiparticles can therefore relax in energy through electron--phonon scattering before their excess charge is converted into condensate charge. This accounts for the slower charge relaxation in Eq.~\eqref{eq:schmid}.

As discussed in Ref.~\cite{VH2009}, the relaxation-time approximation provides a qualitatively reasonable description of nonequilibrium properties of superconducting hybrid structures away from the critical region. It is known, however, that this approximation fails to reproduce the correct charge-imbalance relaxation length in the vicinity of $T_c$ \cite{Artemenko1979}. Charge relaxation depends on the injection energy and the dominant relaxation mechanisms \cite{Hubler2010,Chi1979,Chi1980,Clarke1979}. Recent measurements of quasiparticle lifetimes in Al further illustrate the importance of temperature-dependent relaxation \cite{Norowski2026}. At the intermediate temperatures considered in the present work, $T_N=T_S=0.3T_c$ and $0.5T_c$, the approximation allows us to explore the qualitative effect of different relaxation rates on the cooling power. At stronger injection or elevated biases, the independent relaxation-time approximation may cease to give physically admissible distribution functions; the large enhancements at $W=0.01$ should therefore be regarded as formal model trends. A more accurate quantitative description, particularly at temperatures approaching $T_c$, would require the inclusion of microscopic inelastic collision integrals in the kinetic equations \cite{Kaplan1976,Voutilainen2005,Kopnin2001}.

In conclusion, within the relaxation-time model, persistent charge imbalance in the superconducting lead can enhance the cooling power of an NIS junction by suppressing the electric current and hence the Joule-heating term $IV$. The enhancement occurs when energy relaxation is sufficiently fast to limit the accompanying reduction in the energy current. The weak-injection calculations show that the qualitative effect survives at lower barrier transparency. Microscopic relaxation and additional heating mechanisms must still be assessed before making quantitative experimental predictions. This suggests that controlling the two relaxation modes separately may provide a route to improving electron refrigeration in superconducting hybrid devices, complementing existing approaches to quasiparticle engineering \cite{Catelani2022}.

The authors thank V. V. Ryazanov for illuminating discussions of the physical mechanisms and temperature dependence of charge-imbalance relaxation.

The work has been supported by Russian Science Foundation project 23-72-00018 ``Study of non-equilibrium and boundary phenomena in superconducting hybrid nanostructures''.

\renewcommand{\refname}{}

\end{document}